\documentclass[conference,compsoc]{IEEEtran}
\ifCLASSOPTIONcompsoc
  \usepackage[nocompress]{cite}
\else
  \usepackage{cite}
\fi
\ifCLASSINFOpdf
\else
\fi
\usepackage{graphicx} 
\usepackage{tikz}
\usepackage{amsmath}
\usepackage{xurl}     
\usepackage{hyperref} 
\usepackage{url}
\usepackage{pifont}    
\usepackage{wasysym}  
\usepackage{caption}
\usepackage{filecontents}
\usepackage{multirow} 
\usepackage{svg}
\usepackage{listings}
\usepackage[table,xcdraw]{xcolor}
\usepackage{fvextra}   
\usepackage{algorithm}
\usepackage[noend]{algpseudocode} 
\usepackage{booktabs}
\usepackage{tabularx}
\usepackage{enumitem}
\usepackage{xspace}
\usepackage{float}
\usepackage{todonotes}
\usepackage{amsfonts}
\usepackage{amssymb}
\usepackage{amsthm}
\usepackage{booktabs,tabularx,makecell}
\usepackage{tcolorbox}
\lstdefinestyle{logstyle}{
  basicstyle=\ttfamily\tiny,
  breaklines=true,
  breakatwhitespace=false,
  columns=fullflexible,
  keepspaces=true,
  showstringspaces=false,
  frame=single,
  numbers=none,
  numberstyle=\tiny,
  xleftmargin=1.2em,
  framexleftmargin=1.2em
}

\theoremstyle{definition}

\newcommand{\smalltt}[1]{{\small\texttt{#1}}}
\usepackage[noend]{algpseudocode}
\newcommand{\Phase}[1]{\Statex \hspace*{\algorithmicindent}\textit{// #1}}
\newcommand{\numCrashes}{22\xspace}
\newcommand{\numDecoder}{9\xspace}
\newcommand{\numProtocol}{14\xspace}
\newcommand{\totalBugs}{45\xspace}

\newcommand{\eg}{\emph{e.g.}\xspace}
\newcommand{\ie}{\emph{i.e.}\xspace}
\newcommand{\etc}{\emph{etc.}\xspace}

\newcommand{\core}{five}

\newcommand{\mypara}[1]{\noindent\textbf{#1.}\xspace}

\newcommand{\systemtitle}{\textsc{Tesseract}\xspace}

\newcommand{\system}{\textsc{\small{Tesseract}}\xspace}
\newcommand{\asnfuzzgen}{\textsc{\small{ASNFuzzGen}}\xspace}

\newcommand{\cmark}{\ding{51}}
\newcommand{\xmark}{\ding{55}} 

\newcommand{\mutationBugs}{34}
\newcommand{\syntacticBugs}{20}
\newcommand{\encodingBugs}{13}
\newcommand{\structureBugs}{7}
\newcommand{\valueBugs}{14}
\newcommand{\otherBugs}{11}

\begin{document}
%
\title{
Well-Formed Enough to Reach, Malformed Enough to Break: Implementation-Aware, Black-Box Fuzzing of 5G Core NGAP Implementations
}

\author{\IEEEauthorblockN{G M Tasnim Alam}
\IEEEauthorblockA{
Stony Brook University\\
New York, USA\\
gmalam@cs.stonybrook.edu}
\and
\IEEEauthorblockN{Omar Chowdhury}
\IEEEauthorblockA{
Stony Brook University\\
New York, USA\\
omar@cs.stonybrook.edu}
}


%


\maketitle

\begin{abstract}

The Next Generation Application Protocol (NGAP) carries control-plane messages between base stations and the 5G Core’s Access and Mobility Management Function (AMF). A compromised base station can send crafted messages that trigger AMF bugs, potentially disrupting service for every user the AMF serves. Since production AMFs are closed-source and open-source implementations are too heterogeneous for uniform instrumentation, testing AMFs across implementations requires black-box techniques. NGAP’s highly structured messages pose a challenge for black-box fuzzers. The parser often rejects syntactically malformed messages before downstream logic can check their field values in the current protocol context. To reach that logic, most prior black-box fuzzers preserve message syntax while testing contextually incorrect values. This approach can expose bugs in downstream logic, but it can miss bugs that arise when a lenient parser accepts a malformed message and passes it to a handler.

A black-box fuzzer must therefore decide how to divide its testing effort between syntactically malformed messages and syntactically valid messages with contextually incorrect field values.
The same syntactic malformed message may be rejected by one implementation yet trigger a bug in another. Our study of five open-source NGAP implementations shows that the most productive balance varies by implementation. To adjust this balance for each target, we present \textsc{Tesseract}, a black-box fuzzer built around \textit{mutation profiles}. Each profile specifies how often to apply mutations that violate message syntax or preserve syntax while changing field values. \textsc{Tesseract} allocates testing effort across profiles rather than individual mutation operators. It updates these allocations at runtime using observed crashes, violations of specification-derived assertions, and differences in how the implementation and a reference decoder handle the same input. \textsc{Tesseract} discovered 45 previously unknown bugs, 26 of which have been assigned CVEs.
\end{abstract}

\section{Introduction}\label{intro}

The Access and Mobility Management Function (\textbf{AMF}) is the entry point of the 5G Core control plane: every user equipment (\textbf{UE}) that registers, authenticates, or moves between cells is serviced by an AMF. Base stations (\textbf{gNBs}) communicate with the AMF over the N2  interface using the Next Generation Application Protocol (\textbf{NGAP}). It carries both gNB-level management procedures (\eg, NG Setup), and UE-associated signaling that encapsulates Non-Access Stratum (\textbf{NAS}) messages for registration, authentication, and \textbf{PDU} (Protocol Data Unit) session establishment. Since a single AMF serves many gNBs and their UEs, a bug in its NGAP handling can deny service to all its subscribers. 
This attack surface is ever-expanding: disaggregated RAN architectures and small-cell deployments place gNBs in less trusted locations and under the control of more parties~\cite{oh_my_ran, oran_security}, and attackers have already cloned operator femtocells that the core accepted as legitimate~\cite{kt_femtocell}. 
A compromised gNB can send malformed NGAP messages directly to the AMF~\cite{ransacked}, including messages carrying malformed NAS payloads. 
A malicious UE can also send NAS messages through a legitimate gNB, which can unsuspectingly forward them to the AMF inside NGAP messages. 
The robustness of NGAP and embedded NAS processing is thus critical to network reliability and availability. 
\textit{This paper  
proposes to check the robustness of NGAP implementations by developing an automated black-box testing approach called \system}. 

\begin{figure}[t]
        \centering
    \includegraphics[width=\columnwidth]{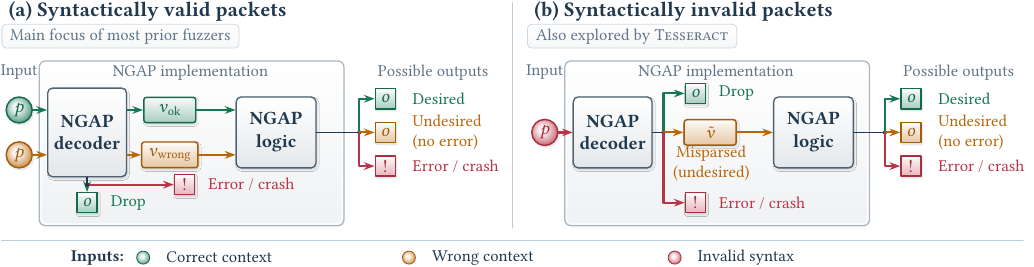}
    \caption{Conceptual decomposition of an NGAP implementation, and its potential bug classes}
    \label{fig:bug_classes}
\end{figure}

Before discussing \system{}'s approach, 
we first focus on the gap left by most prior work that \system aims to 
address. 
Without loss of generality, 
an NGAP implementation can be conceptually decomposed into to two logical components: the NGAP 
protocol message/packet/PDU\footnote{We use the terms ``packet'' and ``message'' interchangeably throughout this paper.} parser/decoder; the downstream NGAP protocol logic (see Figure \ref{fig:bug_classes}). 
The decoder checks the syntactic correctness of the incoming protocol packet, and 
should forward the parsed field values to the protocol logic only when the packet is syntactically well-formed. 
The protocol logic checks whether the parsed field values make sense in the current context, and if it does, 
it updates the implementation state and generates the corresponding output packets. 
Consequently, effectively testing an NGAP implementation essentially boils downs 
to checking the correctness of both its logical components thoroughly.  

Testing the two logical components of an NGAP implementation, however, naturally induces different strategies 
that are, unfortunately, at odds with each other. For testing decoders, the most natural approach is to test 
it with syntactically malformed packets, which should be dropped by the decoder, and a non-error response may indicate a bug. Due to the sequential nature of the pipeline, any input test 
packets dropped by the decoder naturally would not reach or exercise the implementation of the protocol logic 
component. Thus testing the latter component naturally induces an approach where syntactically well-formed 
packets with potentially undesirable values are chosen to thoroughly exercise the protocol logic implementation. 
This raises the following natural question: 
\textit{for a unified testing approach that aims to test both components of an implementation, 
what percentage of test inputs should be allocated for testing the decoder, and what percentage should be allocated 
for testing the protocol logic}. This \textit{testing budget allocation problem} is what \system addresses.

The potential solution space for addressing this test budget allocation problem can be primarily categorized into 
two categories: \emph{static allocation} and \emph{dynamic allocation}. There are many 
such possible approaches to static budget allocation, including, assigning budgets proportional or inversely proportional 
to historical bug counts and their classification (\ie, how many historical parser bugs and logic bugs), 
assigning uniform probability, 
assigning higher probability to testing logical bugs as such inputs can also potentially discover bugs in the decoder due to it 
rejecting well-formed packets, \etc Unfortunately, such static approaches, without attempting an exhaustive enumeration, 
can be sub-optimal in the following situations: unavailability of historical bug counts; 
the implementation has a buggier decoder or protocol logic which the static approach is unaware of and thus would waste its 
testing budget; the protocol has a simpler packet format/logic which the static approach is unaware of.  
Overall, static approach is agnostic to the implementation behavior under test, and could substantially waste a big 
portion of its testing budget. Dynamic approaches, to which \system belongs, avoid these limitations but must address two fundamental questions: (1)  what is the \emph{unit of its allocation}? (2) what \emph{feedback} is used to trigger reallocation?  

On the aspect (2) (\ie, feedback of reallocation), the most natural feedback many prior dynamic allocation based approaches~\cite{mopt2019, koike2022slopt,darwin,havoc_mab} have exercised 
is the use of code coverage  (\ie, reallocate when no novel coverage is exposed). 
Although code coverage has been shown to be a time-proven generic feedback mechanism, needing its availability limits the overall application. 
Particularly, such feedback is not immediately available in commercial AMFs, which 
are typically closed-source.  Even among open-source 5G cores, differences in language, architecture, and decoding libraries 
make source-level instrumentation costly to build and maintain for each target~\cite{ransacked}.
This motivates the black-box operating mode of \system, where it uses the following 
externally observable test target behavior as feedback: crashes; violations of logical assertions derived from protocol specifications; 
decoding discrepancies by comparing the target's observed handling of mutated messages with a reference decoder.

For aspect (1), there are several choices for the unit of allocation. 
Some control the allocation by adapting how inputs are selected from the 
input population for mutation, whereas others adapt how mutation operators 
are selected. \system lies in the second category with one distinction. 
Instead of maintaining state capturing effectiveness 
about individual mutation operators and allocating 
budget to them individually, \system first categorizes mutation operators into 
two primary classes: \emph{operators to mutate the syntactic aspect}; 
\emph{operators to mutate the semantic or packet value aspect}. 
It then assigns a Boolean selection flag to each. We organize these
selection flags into what we refer to as \textit{mutation profiles}, each of
which is a pair of selection flags $\langle s_\mathsf{syntax},
s_\mathsf{value}\rangle$, where $s_\mathsf{syntax}$ signifies 
whether a mutation operator that perturbs the syntactic
aspect of a protocol packet should be selected, and $s_\mathsf{value}$ signifies 
whether a mutation operator that changes only packet
field values while preserving syntax should be selected.
Using mutation profiles as the unit of allocation provides an explicit and explainable connection between the mutation operators and the implementation component being tested (i.e., decoder vs. logic).

In our context, \system distinguishes itself from prior work in the following way. 
\textit{First}, most prior fuzzers~\cite{5gcfuzz,amffuzz} embrace a static allocation approach, where the inputs are geared 
towards syntactically valid packets with potentially undesired values (see Figure~\ref{fig:bug_classes}(a)). This is particularly motivated 
by the highly-structured nature of the NGAP packets, whose format-unaware perturbation, even 
a small one, can result in a rejection by the decoder. This is empirically demonstrated by prior work~\cite{ransacked} 
where format-unaware mutations result in 96\% of packets being dropped by the decoder. Such a static 
approach, unfortunately, leaves a large class of potential buggy execution to be undiscovered, that is, 
ill-formed packets being misparsed and forwarded to the protocol logic 
resulting a possibly undesired effect on protocol logic's execution
(see Figure \ref{fig:bug_classes}(b)). One prior work~\cite{fuzzydoo} considers 
a select few syntax-perturbing mutations in addition to the packet field value level mutations, which is, however 
static. In contrast to \system, none of them reallocates testing budget based on implementation behavior. 
As we demonstrate empirically in the Section~\ref{sec:study}, implementations vary in terms of the appropriate allocation 
of mutation profiles. 
\textit{Second}, a select few approaches follow the same static allocation approach but primarily focus on the NAS payload of an NGAP packet~\cite{corecrisis}. \system can mutate both NGAP packets along with its NAS payloads. 
\textit{Third}, unlike \system, some fuzzers rely on code coverage as a feedback mechanism~\cite{ransacked}, limiting their 
application. 
\textit{Finally}, in the general fuzzing context, there are some prior work that use individual mutation operators 
as the unit of reallocation with code coverage as their feedback mechanism~\cite{mopt2019,darwin,havoc_mab,seam_fuzz,karamcheti2018adaptive}. 
Individual operators lack an explicit connection to the implementation component being exercised, which makes them a poor fit for black-box feedback: on free5GC, operator-level allocation found 2 bugs, compared with 6 for \system (Section~\ref{sec:allocation_unit}).

We evaluate \system on five open-source NGAP implementations. \system discovered 45 previously unknown bugs, each verified to have a distinct root cause within its implementation, 26 of which have been assigned CVEs.
Across five trials of 32,000 inputs per trial for each configuration and target,
\system{} found 34 distinct mutation-triggered bugs, compared with
25 for the best fixed profiles selected separately for each target
(36\% more). \system found more bugs on three targets
and matched the best fixed profile on the other two.

In summary, we make the following contributions:
\begin{itemize}
    \item We introduce mutation profiles and show how mutation types (\ie, value, structure, and encoding mutations) affect bug discovery across NGAP implementations. 
    We show that the most productive mutation profile varies across implementations.
    (Section~\ref{sec:study}).
    \item We design and develop \system, 
    an automated black-box fuzzer that uses each target's observed behavior to adjust testing effort among value, structure, and encoding mutations. (Section~\ref{sec:design}).
    \item We evaluate \system on five open-source NGAP implementations, where it discovered 45 previously unknown bugs, 26 of which have been assigned CVEs.
\end{itemize}

\section{Preliminaries and Threat Model}
This section presents the threat model and preliminary 
concepts necessary to understand our contribution.

\begin{figure}[t]
\centering
\includegraphics[width=0.9\columnwidth]{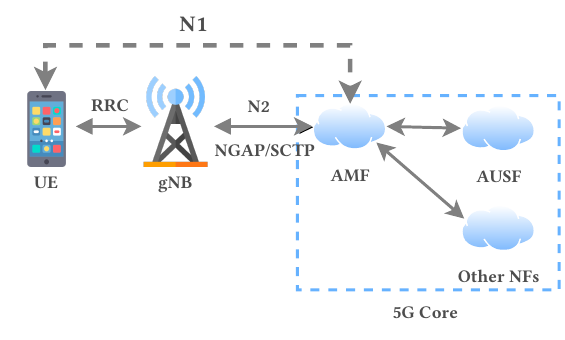}
\caption{High-level 5G architecture. N1 is a logical interface carried over RRC and N2.}
\label{fig:5g}
\end{figure}

\mypara{5G Core and the N2 Interface}\label{sec:bg-ngap}
A 5G network consists of user equipment (UE), the radio access network (RAN), and the 5G Core (5GC) (Figure~\ref{fig:5g}). UEs connect over the air to base stations (gNBs), which in turn connect to the 5GC. Among the 5GC's network functions, the Access and Mobility Management Function (AMF) is the control-plane entry point for the RAN, handling UE registration, authentication, connection management, and mobility.

A gNB connects to the AMF over the N2 interface, where the two exchange control-plane signaling using NGAP~\cite{ngap_spec} over SCTP. A single AMF typically serves many gNBs at once. 
NG Setup is the first NGAP procedure initiated after the transport association becomes operational.
NGAP procedures fall into two classes. \emph{Non-UE-associated} procedures (\eg, RAN Configuration Update) manage the NG connection itself. \emph{UE-associated} procedures concern an individual UE: the gNB relays the UE's Non-Access Stratum (NAS) messages to the AMF, without interpreting them, inside NGAP messages (\eg, Initial UE Message, Uplink NAS Transport). The AMF's NGAP processing therefore sits on the path of every control-plane interaction between the RAN and the core. To serve these procedures, the AMF exchanges information with other network functions over service-based interfaces, for example, with the Authentication Server Function (AUSF) during UE authentication.

\mypara{NGAP Message Structure}\label{sec:bg-structure}
NGAP messages are defined in ASN.1~\cite{ngap_spec}. 
ASN.1 defines a message's abstract structure: each value has a type, either primitive (\eg, BOOLEAN, INTEGER) or constructed (\eg, SEQUENCE, CHOICE), and constructed values contain nested values. Encoding rules map this structure to bytes; tag-based rules such as BER encode each value as a tag-length-value triple $\langle t, \ell, v\rangle$.
Each NGAP message is an \emph{initiating}, \emph{successful outcome}, or \emph{unsuccessful outcome} message, identified by a procedure code and carrying a criticality and a procedure-specific value. This value is a container of information elements (IEs), each encoded as an IE identifier, a criticality, and the IE value, which ranges from simple integers and strings to deeply nested structures. Messages and many IEs are also extensible, so that later releases can add fields while remaining compatible with earlier ones.

The specification marks each IE as mandatory, optional, or conditional. 
Presence requirements are specified in the ASN.1 information object definitions, but decoders do not necessarily enforce them, leaving additional checks to the application logic.
The response to erroneous, unknown, or missing IEs depends on their criticality, the error category, and the procedure. The receiver may reject the procedure, ignore an IE, or continue while reporting the error through a procedure response or an Error Indication.
Such responses, together with the absence of an expected response, 
serve as an externally-observable proxy of the message processing. 

\mypara{ASN.1 Packed Encoding Rules}\label{sec:bg-aper}
NGAP messages are serialized using the Aligned Packed Encoding Rules (APER)~\cite{ituX691}. 
Unlike tag-based encodings, APER omits ASN.1 tags, although NGAP explicitly encodes procedure codes and IE identifiers as protocol fields.
The encoding interleaves field contents with compact control fields: a \emph{preamble} bitmap marks which optional components are present, an \emph{extension bit} indicates whether extended content follows, \emph{length determinants} precede variable-length values, \emph{choice indices} select among alternatives, and \emph{padding bits} align fields to octet boundaries. In NGAP, each IE value is additionally encoded as an \emph{open type} prefixed by its length, so that receivers can skip unrecognized IEs.

Because APER is not self-describing, the receiver must enforce the applicable constraints through decoding and validation, such as length ranges, permitted characters, open type lengths, and extension bits. A decoder that skips any check may produce a well-formed-looking message from invalid bytes and pass it to the application logic.
The NAS messages carried inside NGAP are not defined in ASN.1. 
They use a separate encoding with several field formats, including value-only, type-value, length-value, and type-length-value formats~\cite{3gpp24501}, in which variable-length fields carry explicit length indicators, and the AMF decodes them with separate code after NGAP decoding.

\mypara{Threat Model}\label{sec:threat}
We consider two adversaries. The first controls a gNB connected to the
target AMF, obtained through compromise, cloned small-cell
credentials~\cite{kt_femtocell}, or control of a RAN component in a
multi-vendor or multi-operator deployment~\cite{oran_security,
oh_my_ran}. Because the gNB holds an authorized transport connection,
protections such as IPsec do not block its messages. It can open Stream Control Transmission Protocol (SCTP)
associations and send arbitrary NGAP messages that violate value,
structure, or encoding constraints. Since NG Setup is the first NGAP
procedure (\S\ref{sec:bg-ngap}), the AMF's decoder is reachable before
any UE registers. To reach UE-associated procedures, we also assume
this adversary controls a UE with valid subscriber credentials.

The second adversary controls only a UE with a valid subscription. It
cannot send NGAP messages, but it can send arbitrary NAS payloads that
a benign gNB relays unchanged inside NGAP, reaching the AMF's
post-authentication handling. Both adversaries aim to crash the AMF or
downstream network functions, deny service, or drive them into states
the specification forbids.

\system{} uses only these capabilities and the AMF's externally
observable behavior; it requires no source code, binaries, logs,
coverage, or internal state. Radio-interface attacks, direct injection
into service-based interfaces, and attacks from an already-compromised
core are out of scope.

\section{Motivation of TESSERACT}\label{sec:study}
We now present 
the motivation behind the following three 
design aspects of \system through empirical evaluation: 
\ding{182} the need to consider both decoder and logic bugs in NGAP; 
\ding{183} the need for dynamic allocation; 
\ding{184} the need for mutation profiles instead of individual mutation operators as unit of allocation. 

\begin{figure}
    \centering
    \includegraphics[width=0.9\columnwidth]{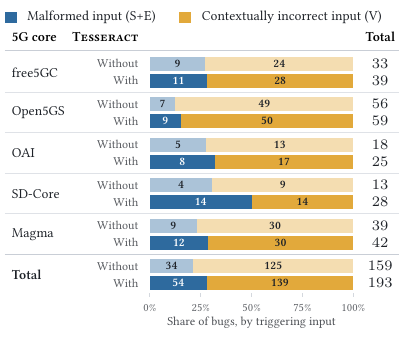}
    \caption{NGAP bugs in Open-source 5GC implementations}
    \label{fig:historical_bugs}
\end{figure}
\subsection{Decoder and Logic Bugs}
Conceptually it is apparent that a thorough testing approach should 
test both logical components (\ie, decoder and logic) of an NGAP implementation.  
Theoretically, one could potentially argue that the simple message format or 
robust/mature message parser do not warrant focusing on testing the decoder. 
Although such an argument can be made for protocols with simpler protocol 
packet format (\eg, TCP), it, unfortunately, does not hold true for NGAP's packet 
format, which is not context-free due to its use of ASN.1. Mature ASN.1 
decoder generators exist, but they often do not check additional protocol-context-dependent
checks desired by the protocol specification. To validate the motivation behind testing the decoder, we rely on 
studying the historical bugs collected from public issue tracker on the NGAP implementation of the 5 open-source 5GC. Figure \ref{fig:historical_bugs} 
decomposes the historical bugs by the input that triggers them: syntactically malformed (structure or encoding) or contextually incorrect (value).
Without considering the bug discovered by \system, roughly 22\% of bugs are triggered by syntactically malformed input, justifying the need to test with such input. When including the bugs discovered 
by \system, bugs triggered by malformed input rise to 28\% of all bugs.

\subsection{Dynamic Allocation and Mutation Profile} 
\label{sec:mutation-types}
One can naturally understand the motivation for dynamically allocating the 
testing budget instead of a static budget due to diversity of the implementations (\ie, 
some implementations have better decoder/logic than others). This is observable also 
in the historical bug data in Figure \ref{fig:historical_bugs}. As an example, only about 13\% of Open5GS bugs are 
triggered by malformed input.
In contrast, about one third of SD-Core bugs are triggered by syntactically malformed inputs. It is clear from the 
data that having the testing approach that has a static allocation is unlikely to 
satisfy both these types of implementations and would induce a lot of test case wastage in 
at least one. 


\mypara{Mutation Profile}
In addition to the historical data, we also perform our own experiment, which demonstrates 
the same fact that implementations differ and thus warrants a dynamic allocation of testing 
budgets instead of a static one. Before explaining our empirical study, we concretize the notion 
of a \emph{mutation profile}. Recall that, a mutation profile is a pair of selection flags that dictate 
whether packet would go through syntactic, value level perturbations, or both. Due to the use 
of ASN.1, the syntactic format of an NGAP packet is induced by two aspects: the structure/type, 
and its APER encoding. As such we further decompose the syntactic selection flag into two 
fine-grained selection flags: one capturing whether a packet would go through the structural/type mutations in the 
ASN.1 level, and another capturing whether a packet would go through the encoding mutations. 
Thus, a profile essentially is a triple of selection flags controlling the mutation of structure/type, encoding, and value.

\mypara{Experiment}\label{sec:study-setup}
We study the AMFs of five widely used open-source 5G cores: Open5GS v2.7.6, OpenAirInterface (OAI) v2.2.0, Magma5G v1.9.0, free5GC v4.1.0, and SD-Core v2.0.2. 
Each AMF runs in an isolated container with its default configuration and is restarted after every test input, where each input is a sequence of NGAP messages.

\emph{Selected mutation profiles}: We evaluate seven mutation profiles (\textit{V, S, E, S+V, V+E, S+E,} and \textit{S+V+E}). 
Each profile uses the same mutation engines, seed messages, and bug oracles as \system, but with a static allocation that is not adjusted during testing.
We run five independent trials for each configuration on each target, with 32,000 test inputs per trial. 
For each profile and target, we report the union of distinct, root-cause-confirmed bugs discovered across the five trials. 

\emph{Bug identification}: A campaign reports a candidate bug when the target crashes, violates a logical assertion, or exhibits a decoding discrepancy with the reference decoder (Section~\ref{sec:design-oracles}). We validate candidate reports against the protocol specifications and implementation behavior before counting them as confirmed bugs. 
\otherBugs{} bugs are triggered by message sequence; \system exposes them through message selection and sequence mutation and detects them using its bug oracle. For comparison in this section we exclude these bugs and consider the remaining \mutationBugs{} bugs.

\begin{figure}[t]
\centering
\includegraphics[width=0.9\columnwidth]{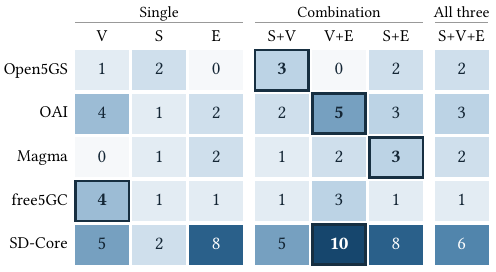}
\caption{Total mutation-triggered bugs discovered under each combination of mutation types (V: value, S: structure, E: encoding). Each cell reports the union across five trials of 32,000 test inputs each. Outlined cells mark the most productive combination for each implementation. Bugs triggered by sequences without value, structure, or encoding mutations are excluded.}
\label{fig:study_heatmap}
\end{figure}

\mypara{Findings}\label{sec:study-results}
Figure~\ref{fig:study_heatmap} shows the number of mutation-triggered bugs each mutation profile found in each implementation. 

\emph{Effect of syntactically malformed messages}: 
To reduce early rejection by decoders and avoid wasting the testing
budget, some prior fuzzers preserve message syntax while generating
contextually incorrect messages. However, we discovered 20 bugs across
the five targets through structure and encoding mutations, compared
with 14 through value mutations. These findings demonstrate the
importance of testing syntactically malformed messages.


\emph{Effect of contextually incorrect messages}: 
On free5GC, syntactically malformed messages exposed only two bugs,
while value mutations exposed four. Value mutations also found four
bugs on OAI. These results show that generating contextually incorrect
messages remains productive for some targets.

\emph{Effect of static mutation profiles}: 
Figure~\ref{fig:study_heatmap} shows that the most productive mutation
profile varies across implementations. A profile that performs well
on one target may be less productive on another. For example,
\textit{V}, which produces syntactically valid but contextually
incorrect messages, is the most productive profile for free5GC.
However, applying this profile across all five targets finds only
14 of the \mutationBugs{} mutation-triggered bugs. Thus, the best
profile for one implementation may not work well for others.

\subsection{The Unit of Dynamic Allocation}\label{sec:allocation_unit} 
The next aspect of \system we motivate is our choice of 
mutation profile as the unit of allocation instead of 
individual mutation operators as proposed by prior work in the context 
of general fuzzing \cite{mopt2019,koike2022slopt,darwin,havoc_mab}. The main difference between the setting 
in the prior work and ours is that due to our black-box mode 
we do not have any code coverage feedback. We establish this 
with an experiment, which maintains state per mutation profile 
and per mutation operator, respectively, and adapt profile and operator 
level, respectively, for dynamic allocation.

\begin{figure}[t]
    \centering
    \includegraphics[width=0.9\columnwidth]{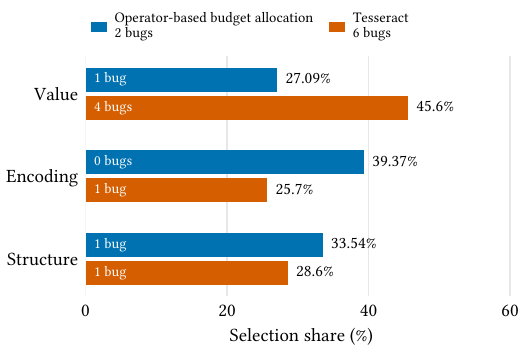}
    \caption{Comparison between Mutation Operator based adaptive scheduling and \system{} budget allocation on free5GC over 32,000 inputs.}
    \label{fig:free5gc_operator_comparison}
\end{figure}

\mypara{Experiment: Operator-based versus profile-based allocation}
Figure~\ref{fig:free5gc_operator_comparison} compares the two schedulers
on free5GC under the same 32,000-input budget. 
The operator-based scheduler uses the same Thompson sampling~\cite{thompson1933} allocator and reward as \system, but treats each of the 104 individual mutation operators as an arm instead of each profile; both were run for five trials.
The operator-based run found 2 bugs on free5GC, compared with 6 for \system{}. In the operator-based
run, encoding accounted for 39.37\% of individually logged operator
applications and structure for 33.54\%, while value accounted for
27.09\%. With profile-based scheduling, \system{} allocated its largest
budget share to value mutations (45.6\%), consistent with value alone
finding the most bugs in our static-profile study. 
These results suggest that operator-based allocation may require a
larger testing budget to explore individual operators or more effective
reward attribution in the absence of code coverage. When multiple
mutation operators are applied to a single packet, determining which
individual operator triggered a bug is difficult.
\label{sec:design}
\begin{figure*}[t] 
\centering 
\includegraphics[width=0.9\textwidth]{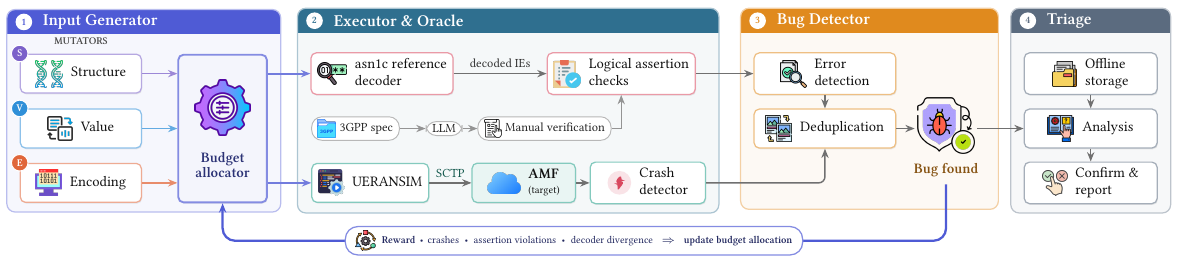} 
\caption{High level overview of \system} 
\label{fig:ngapfuzz} 
\end{figure*}

\section{\systemtitle Design} \label{sec:design}

\subsection{Overview}\label{sec:design-overview}
Figure~\ref{fig:ngapfuzz} shows the architecture of \system. Guided by the findings of Section~\ref{sec:study-results}, \system decides at runtime how much of its testing budget to adjust for each mutation type of a profile, using only what it can observe from outside the target. In each iteration, the \emph{budget allocator} selects a combination of mutation types (Section~\ref{sec:design-allocation}), the corresponding \emph{mutation engines} produce a test input (Section~\ref{sec:design-mutation}), and the \emph{executor} sends it to the target AMF (Algorithm~\ref{alg:tesseract}). Three \emph{bug oracles} then judge the outcome: a crash detector, a reference decoder, and an assertion checker whose assertions are derived from the specification before testing (Section~\ref{sec:design-oracles}). Finally, \system deduplicates each detected bug by its signature and credits new bugs to the selected combination (Section~\ref{sec:design-attribution}), which informs the allocator's next decision.

\subsection{Test Inputs and Mutation Engines}\label{sec:design-mutation}

A test input is a sequence of NGAP messages. \system{} maintains a set
$\mathcal{S}$ of seed sequences of benign messages, which bring the AMF
into the states in which each procedure is processed, and a
pre-generated valid message $\hat{m}_\tau$ for each NGAP message type
$\tau$. To build an input, \system{} takes a seed sequence
$s = \langle m_1, \ldots, m_k \rangle \in \mathcal{S}$, selects a message
type $\tau$, and appends a mutated copy of $\hat{m}_\tau$:
\begin{equation*}
  x = \langle m_1, \ldots, m_k,\; M_\delta(\hat{m}_\tau) \rangle
\end{equation*}
where $M_\delta$ is the mutation engine for mutation type
$\delta \in \{V, S, E\}$. The preceding messages place the AMF in the
state required to process the mutated message.

The three engines implement the mutation types defined in
Section~\ref{sec:mutation-types}. The \emph{value engine} $M_V$ changes
IE values within the constraints of the ASN.1 schema; the
\emph{structure engine} $M_S$ omits, duplicates, reorders, or inserts
IEs; and the \emph{encoding engine} $M_E$ corrupts the encoded message,
such as length determinants, extension bits, and the type with which an
IE value is encoded, as well as the encoding of embedded NAS payloads.
When the allocator selects a profile $\pi \subseteq \{V, S, E\}$,
\system{} chooses $\delta$ uniformly at random from $\pi$.


\mypara{State exploration} Beyond mutating message contents,
\system{} varies which message it appends and where the message
appears in the sequence. When appending, it selects among 36 NGAP
message types, including messages the AMF should reject in its current
protocol state (\emph{message selection}). It also mutates the seed
sequence itself, for example, by reordering, removing, or repeating
messages (\emph{sequence mutation}), so that the AMF receives messages
out of order. \system{} explores sequences of increasing length using
iterative deepening search~\cite{korf1985depth}. 
State exploration is
enabled in every configuration we evaluate, including the static
profiles and the replicated baselines, all under the same
32,000-input budget. These inputs exposed the 11 bugs described in
Section~\ref{sequence_vs_selection}.

\subsection{Executor and Bug Oracles}\label{sec:design-oracles}

The executor runs each test input against the target. It establishes
an SCTP association with the AMF, sends the messages of the input in
order, and records the AMF's responses and the state of the
association. 

It handles the timeouts so that it can terminate a test input after a timeout in case when the target discards a malformed packet silently. 
The executor also manages the target's life cycle.
After each input execution, it gracefully restarts the target to restore original state and avoid interference with the previous input execution.
It also passes the input and the recorded responses to
the three bug oracles described below. Each oracle judges the outcome
independently, and their reports go to deduplication and attribution
(Section~\ref{sec:design-attribution}), which update the budget allocator. 

\mypara{Crash detector} The crash detector identifies inputs that
terminate the AMF. It monitors the SCTP association: when the AMF
crashes, the association closes abruptly, and no new association can
be established until the target is restarted. \system{} then records
a crash and restarts the target. Crashes of other network functions,
such as the AUSF, do not close the association; they surface later as
assertion violations when subsequent procedures fail
(Section~\ref{sec:rq1}).

\mypara{Logical assertions} Logical assertions identify protocol
violations, in which the AMF handles a syntactically valid well-formed message in a way
the specification forbids, such as accepting a message it should
reject. 
Each assertion states how the
AMF must respond to a given message; for example, a message missing a
mandatory IE with reject criticality must not be processed. 
We derived the 89 assertions from
the specification~\cite{ngap_spec} with an LLM before testing and
validated each manually; testing itself requires no LLM queries.


\mypara{Reference decoder} The reference decoder identifies decoder
bugs, in which the AMF accepts a message the schema forbids or rejects
a valid one. \system{} decodes each mutated message with a reference
decoder (asn1c~\cite{asn1c}), which determines whether the message
conforms to the schema and, if so, which IEs it contains and with
which values and criticalities. A decoding discrepancy is flagged when
the target processes a message that the reference decoder rejects,
which shows that the target's decoder is more lenient than the
specification permits. Discrepancies can also arise when the two
decoders implement different versions of the specification
(Section~\ref{sec:rq4}).


\begin{algorithm}[t]
\small
\caption{\system{}}\label{alg:tesseract}
\begin{algorithmic}[1]
\Require seed sequences $\mathcal{S}$; valid message $\hat{m}_\tau$ per type $\tau$;
  profiles $\Pi$; assertions $\mathcal{A}$; reference decoder $D$; budget $N$
\Ensure stored reports $\mathcal{R}$
\State $\Sigma \gets \emptyset$;\; $\mathcal{R} \gets \emptyset$;\;
  $(\alpha_\pi, \beta_\pi) \gets (1, 1)$ for all $\pi \in \Pi$
\For{$t = 1$ \textbf{to} $N$}
  \Phase{Budget allocator}
  \State $\theta_\pi \sim \mathrm{Beta}(\alpha_\pi, \beta_\pi)$ for all $\pi \in \Pi$;\;
    $\pi_t \gets \arg\max_{\pi \in \Pi} \theta_\pi$
  \Phase{Input generation}
  \State $s = \langle m_1,\ldots,m_k \rangle \gets \Call{SelectSeq}{\mathcal{S}}$
  \State $\tau_t \gets \Call{SelectType}{s}$;\;
    $\delta \gets$ uniform from $\pi_t \subseteq \{V, S, E\}$
  \State $(m_t, \mu_t) \gets M_\delta(\hat{m}_{\tau_t})$
    \Comment{$\mu_t$: mutation applied}
  \State $x_t \gets \langle m_1, \ldots, m_k, m_t \rangle$
  \Phase{Executor}
  \State $(\rho_t, \mathit{alive}) \gets \Call{Execute}{x_t}$
    \Comment{$\rho_t$: AMF responses}
  \Phase{Bug oracles}
  \State $o_t \gets \bot$;\; $d_t \gets D(m_t)$ \Comment{reference decoding}
  \If{$\neg\mathit{alive}$} $o_t \gets \textsc{crash}$
  \ElsIf{$d_t = \textsc{reject} \wedge \Call{Processed}{\rho_t}$}
    $o_t \gets \textsc{decode}$
  \ElsIf{$\exists\, a \in \mathcal{A}: \neg a(d_t, \rho_t)$}
    $o_t \gets a$
  \EndIf
  \Phase{Deduplication and reward}
  \State $\sigma_t \gets (\tau_t, \mu_t, o_t)$;\; $r_t \gets 0$
  \If{$o_t \neq \bot \wedge \sigma_t \notin \Sigma$}
    \State $\Sigma \gets \Sigma \cup \{\sigma_t\}$;\;
      $\mathcal{R} \gets \mathcal{R} \cup \{(x_t, \rho_t, \sigma_t)\}$;\; $r_t \gets 1$
  \EndIf
  \State $\alpha_{\pi_t} \gets \alpha_{\pi_t} + r_t$;\;
    $\beta_{\pi_t} \gets \beta_{\pi_t} + 1 - r_t$
  \State \Call{RestartTarget}{}
\EndFor
\State \Return $\mathcal{R}$ \Comment{to offline triage}
\end{algorithmic}
\end{algorithm}

\subsection{Bug Detection and Deduplication}\label{sec:design-attribution}

A crash, an assertion violation, or a decoding discrepancy each counts as a report. \system summarizes each one by a signature consisting of the message type, the mutation applied, and the observed outcome from the target and oracle, and rewards the selected profile only if the signature has not been seen before. 
For the $t$-th input, let $m_t$ be the appended (mutated) message. Its
signature is
\begin{equation*}
  \sigma_t = \bigl(\tau_t,\; \mu_t,\; o_t\bigr)
\end{equation*}
where $\tau_t$ is the NGAP message type of $m_t$, $\mu_t$ is the
mutation applied to it (\eg, type, operator, and modified IE), and $o_t$ is
the reported outcome where $o_t \in \{\textsc{crash},
\textsc{assert}, \textsc{decode}\}$.
This signature under-approximates bug identity: distinct signatures may share a root cause, so a bug may occasionally be rewarded more than once, but distinct bugs are rarely merged. Without deduplication, a shallow bug that is triggered repeatedly would keep rewarding the same combination and draw the budget toward it.


\subsection{Budget Allocation}\label{sec:design-allocation}

\system{} treats budget allocation as a multi-armed bandit problem in
which each arm is one of the seven mutation profiles studied in
Section~\ref{sec:study}. Because each profile applies its mutation
types with equal probability, selecting profiles uniformly gives each
of the three mutation types an equal share (33.33\%) of the budget,
and the allocator starts from this uniform allocation. Before
generating each input, the allocator selects a profile. After
execution, it assigns that profile a reward of one if the input
produces a previously unseen report signature and zero otherwise
(Section~\ref{sec:design-attribution}).

The allocator selects profiles with Thompson
sampling~\cite{thompson1933,russo2018tutorial}. It maintains a Beta
posterior over each profile's probability of producing a new
signature, starting from a uniform prior, and updates it with each
reward. Before each input, it draws one sample from each posterior and
selects the profile with the highest sampled value. As profiles that
yield new signatures are selected more often, the budget shifts toward
the mutation types they contain, while every type can still be
selected.

The allocator uses only externally observable outcomes, and its
selection policy can be replaced without changing the mutation engines
or bug oracles.

\subsection{Triage}\label{sec:design-triage}

\system{} stores each report with a new signature for offline
analysis, together with the test input and the target's recorded
responses, so that it can be replayed. We then triage the stored
reports manually in three steps. \emph{First}, we replay the input and
validate the report against the specification and the target's
behavior, discarding false positives such as timeouts on inputs the
specification allows the target to drop silently. \emph{Second}, we locate
the root cause in the target's source code and group reports whose
signatures differ but share a root cause, so that each bug is counted
once. \emph{Third}, we report each confirmed bug to the implementation's
developers. Section~\ref{sec:rq1} lists the resulting bugs and their
disclosure status.
\section{Implementation}\label{sec:impl}

We implemented \system in Python, with a C++ extension of UERANSIM~\cite{ueransim}. It has three primary components.

\mypara{Input Generator} It contains the mutation engine which groups the low level operators to high level structure, value and encoding mutators. Structure mutator operates on the ASN.1 schema and value mutator assigns value on the structured schema. As existing ASN.1 libraries encode only schema-conforming messages, we built our own APER encoder in Python according to ITU-T X.691~\cite{ituX691} that lets the control of the encoding, such as extension bits and length determinants, be set independently. Encoding mutator utilizes this custom encoder to perturb the encoding rules during the encoding process and produce the final protocol message. Encoding mutator also handles embedded NAS payloads. 

\mypara{Executor and oracles} UERANSIM serves as the executor. It maintains the SCTP association with the AMF, transmits the input generated by the input generator and observes the response from the AMF. The crash detector and the 89 logical assertions are implemented as a UERANSIM module. The extension also uses UERANSIM's asn1c-generated decoder~\cite{asn1c} as the reference. This UERANSIM extension is written in C++.

\mypara{Budget allocator and targets} The budget allocator takes the reward as an input and it adjusts budget for next iteration. Its policy can be replaced. This component is written in Python. Targets run in Docker, from source builds, or, for SD-Core, on Kubernetes, and are restarted after each input is finished executing. A new target requires only the AMF's address and one subscriber's credentials. 
\section{Evaluation}\label{sec:eval}

We evaluate \system by answering the following research questions:
\begin{itemize}
    \item \textbf{RQ1:} How effective is \system at finding bugs in NGAP implementations?
    \item \textbf{RQ2 (Ablation Study): } Does dynamically adjusting the budget at runtime find more bugs than static allocations?
    \item \textbf{RQ3: } How does \system{}'s dynamic allocation adapt to each implementation?
    \item \textbf{RQ4: } How accurate are \system's bug oracles?
    \item \textbf{RQ5:} How does \system compare with existing NGAP fuzzers?
\end{itemize}

\begin{table}[t]
\centering
\small
\setlength{\tabcolsep}{4pt}
\renewcommand{\arraystretch}{1.15}
\resizebox{\columnwidth}{!}{%
\begin{tabular}{l c c c l c c}
\hline
\textbf{Name} & \textbf{Language} & \textbf{Version} & \textbf{Release Date} & \textbf{Fuzz Approach} & \textbf{NGAP} & \textbf{NAS} \\
\hline\hline 
Open5GS      & C     & 2.7.6 & July, 2025 & Black-box & \cmark & \cmark \\
OAI          & C/C++ & 2.2.0 & Dec, 2025 & Black-box & \cmark & \cmark \\
free5GC      & go    & 4.1.0 & Aug, 2025 & Black-box & \cmark & \cmark \\
SD-Core      & go    & 2.0.2 & Sept, 2025 & Black-box & \cmark & \cmark \\
Magma 5G     & C/C++ & 1.9.0 & May, 2025 & Black-box & \cmark & \cmark \\
\hline
\end{tabular}%
}
\caption{Cellular components tested by \system}
\label{tab:fuzz-targets}
\end{table}

\subsection{Experiment Setup}\label{sec:exp-setup}

\mypara{Targets} We evaluate \system on the AMFs of the \core{} open-source 5G cores from our study: Open5GS, OpenAirInterface, Magma, free5GC, and SD-Core~\cite{open5gs,oai5gcn,magma5g,free5gc,sdcore}. All are actively maintained, and we use the latest stable release of each at the time of evaluation (Table~\ref{tab:fuzz-targets}).
We follow established fuzzing evaluation guidelines~\cite{evalfuzz,prudentfuzzsok} in using multiple independent trials and a fixed input budget.

\mypara{Baselines} Our primary baselines are the seven static profiles of our study (Section~\ref{sec:study-setup}), one for each combination of mutation types. They share \system's mutation engines, executor, seeds, and oracles and differ from it only in that their mutation type budget allocation.
For RQ5, we additionally compare with existing fuzzers in two ways. \emph{First}, we re-implement the mutation strategies of three black-box AMF fuzzers, AMFuzz~\cite{amffuzz}, 5GC-Fuzz~\cite{5gcfuzz}, and FuzzyDoo~\cite{fuzzydoo}, as fixed configurations within \system's framework, following the description in each publication; we refer to them as AMFuzz-S, 5GC-Fuzz-S, and FuzzyDoo-S to make clear that they replicate the strategies, not the original tools. \emph{Second}, we compare code coverage with the original ASNFuzzGen, the structure-aware grey-box NGAP fuzzer of RANsacked~\cite{ransacked}.

\mypara{Budget} Each campaign of \system including the static profiles and the replicated prior works run 32,000 test inputs. We measure the budget in test inputs rather than time because execution speed varies widely across targets, which would otherwise give faster targets more tests.

\mypara{Metrics} We measure (i) the number of unique bugs, verified by root-cause analysis (Section~\ref{sec:design-triage}); (ii) the share of the budget \system allocates to each mutation type (RQ3); (iii) the precision of each oracle (RQ4); and (iv) the coverage of the AMF's NGAP handling code (RQ5). 

\mypara{Trials} Each experiment is repeated in 5 independent trials. 
We report the union of distinct bugs across five trials for each configuration.

\mypara{Environment} All experiments ran on a machine with 6 CPU cores and 16 GB RAM running Ubuntu 22.04 except Magma 5G (deployed on Ubuntu 20.04) with targets deployed as described in Section~\ref{sec:impl}.

\begin{table}[t]
\centering
\scriptsize
\setlength{\tabcolsep}{4pt}
\renewcommand{\arraystretch}{1.15}
\begin{tabular}{l|ccc|c}
\hline
\hline
\textbf{Target} &
\textbf{Crashes} &
\textbf{Decoder bugs} &
\textbf{Protocol violations} &
\textbf{Total} \\
\hline
free5GC  & 4 & 2 & 3 & 9 \\
\hline
OAI      & 4 & 1 & 4 & 9 \\
\hline
Open5GS  & 0 & 3 & 0 & 3 \\
\hline
SD-Core  & 13 & 2 & 2 & 17 \\
\hline
Magma 5G  & 1 & 1 & 5 & 7 \\
\hline
\rowcolor{gray!20}
\textbf{Total} & \textbf{\numCrashes{}} & \textbf{\numDecoder{}} & \textbf{\numProtocol{}} & \textbf{\totalBugs{}} \\
\hline
\hline
\end{tabular}
\caption{Unique bugs found by \system across \core{} 5G Core.}
\label{tab:total_unique_bugs}
\end{table}

\subsection{RQ1: Bug Discovery}\label{sec:rq1}

\system{} found 45 previously unknown bugs across the five implementations (Table~\ref{tab:total_unique_bugs}). We count a bug once per implementation it affects: within each implementation, every bug has a distinct root cause, and a flaw found in several implementations counts once in each, since each requires its own fix.
We reported all of them to the developers; 42 have been confirmed, 14 fixed, and 26 assigned CVEs. Every implementation was affected, with SD-Core accounting for the most bugs (17), followed by free5GC and OAI (9 each), Magma (7), and Open5GS (3).

\mypara{Bug classes} The bugs discovered by \system fall into three classes, each detected primarily by one of \system's bug oracles. 
22 are \emph{crashes}, which terminate the AMF or a network function it depends on and deny service to the UEs it serves. The crash detector catches crashes of the AMF itself, while crashes of other network functions, such as the case study below, surface as logical assertion violations when subsequent procedures fail. 
9 are \emph{parsing issues}, detected by the reference decoder, in which the AMF's decoder either accepts a message it should reject, such as one with a duplicated or missing mandatory IE, or rejects a valid one. 
The remaining 14 are \emph{protocol violations}, detected by the logical assertions, in which the AMF handles a well-formed exchange in a way the specification forbids. Their impact ranges from authentication bypass (two implementations) and acceptance of NAS messages without integrity protection (two) or protected messages as plaintext (four) to accepting NG Setup in invalid states (four), retaining UE contexts after the gNB disconnects (one), and mishandling GMM capabilities (one). 
Since neither parsing errors nor protocol violations crash the AMF, a fuzzer that detects only crashes would miss 23 of the 45 bugs.
\begin{table}[t]
\centering
\scriptsize
\setlength{\tabcolsep}{4pt}
\renewcommand{\arraystretch}{1.15}
\begin{tabular}{l|l|c}
\hline
\hline
\textbf{Input Generation} & \textbf{Operation} & \textbf{Bugs} \\
\hline
Syntactically malformed message   & Encoding mutation  & \encodingBugs{} \\
                                    & Structure mutation & \structureBugs{} \\
\hline
Syntactically valid, contextually invalid & Value mutation     & \valueBugs{} \\
\hline
Protocol state exploration          & Message selection or ordering & \otherBugs{} \\
\hline
\rowcolor{gray!20}
\multicolumn{2}{l|}{\textbf{Total}} & \textbf{\totalBugs{}} \\
\hline
\hline
\end{tabular}
\caption{Root causes of the bugs found by \system{} across five 5G Core}
\label{tab:bug_root_causes}
\end{table}

\mypara{Root causes} Of the 45 bugs, \mutationBugs{} were triggered by message mutations. Syntactically malformed messages triggered \syntacticBugs{} of these bugs (\encodingBugs{} through encoding mutations and \structureBugs{} through structure mutations), while syntactically valid messages with contextually incorrect field values triggered \valueBugs{}. Malformed messages thus accounted for \syntacticBugs{} of the \mutationBugs{} mutation-triggered bugs, supporting the need to allocate testing effort to syntactic violations. The remaining \otherBugs{} bugs surfaced during protocol state exploration when the fuzzer sent a message out of order or in a state where the implementation should have rejected it. The distribution of triggers varied across implementations, consistent with our findings in Section~\ref{sec:study-results}.



\mypara{Case study: stack buffer overflow in OAI's AUSF} During 5G AKA authentication, the UE returns a RES* value of fixed length (16 bytes) in its NAS Authentication Response. When \system's encoding engine enlarged this field to 100 bytes, adjusting its length indicator accordingly, OAI's AMF decoded the message without checking the length against the specification and forwarded the value to the AUSF. The AUSF converts the received value into a fixed-size stack buffer without bounds checking, so the conversion writes past the end of the local \smalltt{res\_star} buffer in \smalltt{handle\_ue\_authentications\_confirmation} (Listing~\ref{lst:ausf-crash}), corrupting adjacent stack memory and crashing the AUSF. Because \system observes only the AMF, it detected this crash indirectly: subsequent registrations failed, violating a logical assertion, and our manual triage traced the failure to the crashed AUSF. An attacker with a valid subscription who sends this response takes the AUSF offline, denying authentication to every UE in the network. The bug is reachable only through an encoding mutation, since value mutations keep RES* within its specified length. It also illustrates the observation in Section~\ref{sec:study-results}: although OAI's NGAP decoder is generated by asn1c, the embedded NAS message is decoded by separate code that does not enforce the specification's length constraint.

\begin{lstlisting}[language=C++, caption={OAI AUSF Buffer Overflow crash (excerpt)}, label={lst:ausf-crash}]
void ausf_app::handle_ue_authentications_confirmation(
    const std::string& auth_ctx_id, const ConfirmationData& confirmation_data,
    nlohmann::json& json_data, Pistache::Http::Code& code) {
  ...
  uint8_t res_star[16] = {0};
  oai::utils::conv::hex_str_to_uint8(
      confirmation_data.getResStar().c_str(), res_star); // <-- Overflow

  ConfirmationDataResponse confirm_response;
  AuthResult auth_result = {};
  uint8_t auth_ctx_id_seaf[16];
  oai::utils::conv::hex_str_to_uint8(
      auth_ctx_id.c_str(),
      auth_ctx_id_seaf);  // authCtxId in SEAF
    ...
  }
\end{lstlisting}

\begin{figure}[t]
    \centering
    \includegraphics[width=0.9\columnwidth]{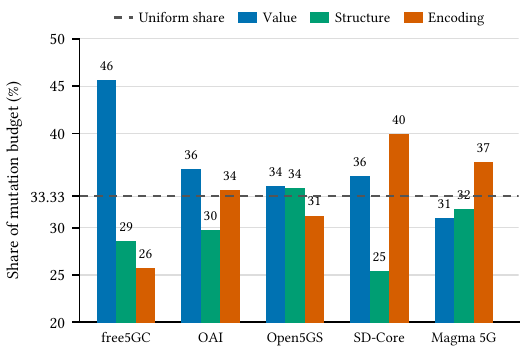}
    \caption{
    Share of the mutation budget allocated to value, structure, and encoding mutations after 32,000 inputs, averaged over five trials. The dashed line marks the uniform share used during start-up.}
    \label{fig:mutation_budget_allocation}
\end{figure}


\begin{table}[t]
\centering
\scriptsize
\setlength{\tabcolsep}{4pt}
\renewcommand{\arraystretch}{1.15}
\begin{tabular}{l|w{c}{1.1cm}w{c}{1.1cm}|c|c}
\hline
\hline
 & \multicolumn{2}{c|}{\textbf{Best static profile}}
 & \multirow{2}{*}{{\scriptsize\system{}}}
 & \multirow{2}{*}{\textbf{Gain}} \\
\cline{2-3}
\textbf{Target} & \textbf{Profile} & \textbf{Bugs} & & \\
\hline
free5GC  & V   & \phantom{0}4 & \phantom{0}6 & +2 \\
\hline
OAI      & V+E & \phantom{0}5 & \phantom{0}7 & +2 \\
\hline
Open5GS  & S+V & \phantom{0}3 & \phantom{0}3 & \phantom{+}0 \\
\hline
SD-Core  & V+E & 10           & 15           & +5 \\
\hline
Magma 5G & S+E & \phantom{0}3 & \phantom{0}3 & \phantom{+}0 \\
\hline
\rowcolor{gray!20}
\textbf{Total} & & \textbf{25} & \textbf{34} & \textbf{+9} \\
\hline
\hline
\end{tabular}
\caption{Unique bugs triggered by message mutations under static and
dynamic allocation. For each target, the static baseline is the profile
that found the most bugs among the studied (S: structure,
V: value, E: encoding) profile in Section \ref{sec:study}. }
\label{tab:fixed_vs_runtime}
\end{table}

\subsection{RQ2 (Ablation Study): Dynamic versus static allocation}
\label{sec:rq2}

Table~\ref{tab:fixed_vs_runtime} compares \system{}'s dynamic allocation
with the seven static mutation profiles evaluated in Section~\ref{sec:study}.
For each target, we use the static profile that found the most bugs on
that target. All configurations used stateful fuzzing. We count only
bugs triggered by message mutations, excluding the \otherBugs{} bugs
triggered by message selection or sequencing.

At start, \system{} allocated approximately equal shares
of its mutation budget to value, structure, and encoding mutations.
The fixed \textit{S+V+E} profile kept all three types equally likely throughout
the campaign and found 14 distinct mutation-triggered bugs across the
five targets (Figure~\ref{fig:study_heatmap}). Under the same input
budget, \system{} found 34. Even when we selected the best fixed
profile separately for each target in hindsight, the fixed profiles
found 25 bugs in total, giving \system{} a 36\% gain
(Table~\ref{tab:fixed_vs_runtime}). On every target, \system{} found the union of the bugs found by the three single-type profiles, which together required three separate 32,000-input campaigns. The nine additional bugs \system{} found were not found by the best static profile for that target in any of its five trials. On Open5GS and
Magma, \system{} matched the best static profile, with three
bugs on each target. Value and encoding mutations formed the best static
profile on both OAI and SD-Core, yet \system{} found two more
bugs on OAI and five more on SD-Core. On free5GC, where value mutations
alone formed the best static profile, \system{} also found two
more bugs. Thus, even when the static profile was selected in hindsight
for each target, \system{} found more bugs on three of the
five implementations.

\subsection{RQ3: Mutation budget allocation per implementation}\label{sec:rq3}

Figure~\ref{fig:mutation_budget_allocation} shows the share of the mutation budget each type received over 32,000 inputs, starting from a uniform allocation.
Starting from a uniform share, both the direction and the size of the adjustment varied by implementation.

The largest shifts occurred on free5GC and SD-Core. On free5GC, the
share of value mutations rose from 33.3\% to
45.6\% at 32,000 inputs. This shift was consistent with the static profile
results, where value mutations alone found the most bugs on free5GC
(Figure~\ref{fig:study_heatmap}).

Although \textit{V+E} was the best static profile on both SD-Core and OAI, the
dynamic allocations differed. On SD-Core, encoding mutations received
the largest final share (about 40\%), followed by value (35\%) and
structure (25\%). On OAI, value mutations received the largest share
(about 35\%), followed closely by encoding (33\%). This difference was
also evident when the two mutation types were tested individually.
On SD-Core, encoding mutations alone found eight bugs and value
mutations alone found five. On OAI, value mutations alone found four
bugs and encoding mutations alone found two.

On Open5GS and Magma5G, the allocation remained relatively close to uniform. On Open5GS, value and structure mutations each received about 34\% of the budget, while encoding mutations received 31\%. On Magma5G, encoding mutations received 37\%, followed by structure at 32\% and value at 31\%. The best static profiles, \textit{S+V} for Open5GS and \textit{S+E} for Magma5G, each found three bugs. Most inputs on these targets produced no reward signal, which may help explain the modest allocation shifts.

These results show that the most productive allocation differs by implementation. No single static allocation is best for every target. By adjusting the balance between syntactically malformed and contextually incorrect inputs at runtime, \system{} matched or exceeded the best static profile on every target and found more unique bugs on SD-Core (+5), free5GC (+2), and OAI (+2).

\subsection{RQ4: Oracle Accuracy}\label{sec:rq4}

\begin{table*}[t]
\centering
\begin{tabular}{lrrrrc}
\toprule
Oracle & Reports & True bugs & Unique & False pos. & Precision \\
\midrule
Crash               & 3635 & 2991 & 21 & 644 & 82\% \\
Logical assertion   & 1054 & 618 & 15 & 436 & 59\% \\
Decoding discrepancy& 527 & 501 & 9 & 26 & 95\% \\
\midrule
Total               & 5216 & 4110 & 45 & 1106 & 79\% \\
\bottomrule
\end{tabular}
\caption{Precision of the three bug oracles used by \system{} across five
5G Core implementations. Report counts are averages over five trials.
Precision is the percentage of reports detected as bugs. The AUSF crash (Section~\ref{sec:rq1}) was detected by a logical assertion, so it is counted under that oracle here and as a crash in Table~\ref{tab:total_unique_bugs}.}
\label{tab:oracle-accuracy}
\end{table*}

\system{} uses three oracles to flag potential bugs from externally
observable behavior. The crash oracle monitors the SCTP connection for
signs of a crash. The decoding oracle flags discrepancies between the
target and a reference decoder on the same input. The logical assertion
oracle checks the target's behavior against assertions derived from the
NGAP specification. We manually triaged flagged reports to determine
whether each indicated an implementation bug. Table~\ref{tab:oracle-accuracy}
reports precision, the fraction of flagged reports that we confirmed as
bugs.

Overall, 79\% of flagged reports corresponded to confirmed bugs. The
decoding discrepancy oracle had the highest precision (95\%). The decoding oracle produced false positives when the reference decoder and the target used different versions of the NGAP specification. The crash oracle achieved
82\% precision. A race between SCTP connection monitoring and graceful
shutdown after a test input could produce a false crash report,
particularly when a target took longer to restart.

The logical assertion oracle had the lowest precision (59\%). Some
implementations silently discarded invalid messages, causing the fuzzer
to timeout. The oracle flagged these timeouts when an assertion
expected a response. During triage, we classified a report as a false
positive if the specification did not clearly require a response to
that input.

\subsection{RQ5: Comparison with Existing Fuzzers}\label{sec:rq5}

Table~\ref{tab:bug_class} compares the bug classes detected by existing
black-box fuzzers and the implementations evaluated in their original
studies. These fuzzers primarily detect crashes. In addition to crashes,
\system{} detects decoder bugs by comparing the target's behavior with
a decoder oracle and protocol logic bugs by
logical assertions checks. The original studies did not evaluate
SD-Core or Magma5G. Our comparison of their replicated mutation
strategies includes both implementations.

Table~\ref{tab:prior_works_comparison} compares the crashes found by
\system{} and three replicated mutation strategies under the same budget
of 32,000 inputs per target. Across five implementations, \system{} found
22 distinct crashes, compared with 14 for FuzzyDoo-S, 12 for 5GC-Fuzz-S,
and 7 for AMFuzz-S. Among the replicated strategies, FuzzyDoo-S also
applies a limited set of encoding mutations. This capability helped it
expose crashes on SD-Core, where a lenient parser can pass malformed
messages to downstream handlers. The results are consistent with the
benefit of the broader set of structure and encoding mutations supported
by \system{}. 
Table~\ref{tab:prior_works_comparison} compares crashes only.
5GC-Fuzz also detects logical bugs through implementation logs,
whereas \system{} checks specification-derived assertions using
externally observable responses.


\begin{table}[t]
\centering
\scriptsize
\setlength{\tabcolsep}{3pt}
\begin{tabular}{@{}lcccccc@{}}
\toprule
\textbf{Approach} & \textbf{free5GC} & \textbf{OAI} &
\textbf{Open5GS} & \textbf{Magma5G} & \textbf{SD-Core} &
\textbf{Total} \\
\midrule
AMFuzz-S~\cite{amffuzz}      & 1 & 1 & 0 & 0 & 5 &  7 \\
5GC-Fuzz-S~\cite{5gcfuzz}    & 3 & 2 & 0 & 1 & 6 &  12 \\
FuzzyDoo-S~\cite{fuzzydoo}    & 3 & 3 & 0 & 0 & 8 &  14 \\
\rowcolor{gray!20}
\textsc{Tesseract} & 4 & 4 & 0 &  1 & 13 & 22 \\
\bottomrule
\end{tabular}
\caption{Crashes discovered with a budget of 32,000 inputs per target.
All approaches used the same hardware and seeds on the targets.}
\label{tab:prior_works_comparison}
\end{table}
\begin{table}[t]\centering
\scriptsize
\begin{tabular}{lcccccc}
\toprule
\textbf{Approach} & \textbf{Crash} & \textbf{Dec.} & \textbf{Prot.} & \textbf{Black-box} & \textbf{Targets} \\
\midrule
AMFuzz~\cite{amffuzz}   & \cmark & \xmark & \xmark & \cmark & 3 \\
5GC-Fuzz~\cite{5gcfuzz} & \cmark & \xmark & log-based & \cmark & 3 \\
FuzzyDoo~\cite{fuzzydoo} & \cmark & \xmark & \xmark & \cmark & 3 \\
\rowcolor{gray!20}
\system & \cmark & \cmark & \cmark & \cmark & 5 \\
\bottomrule
\end{tabular}
\caption{Bug classes each approach detects by design, deployment
assumption, and number of 5G cores evaluated.}
\label{tab:bug_class}
\end{table}
\begin{table}[t]
\centering
\scriptsize
\setlength{\tabcolsep}{4pt}
\renewcommand{\arraystretch}{1.2}
\begin{tabular}{l c l r r}
\toprule
\textbf{Target} & \textbf{Lang.} & \textbf{Baseline} & \textbf{Lines/Stmts} & \textbf{Func} \\
\midrule
Open5GS (AMF) & C  & RANsacked (ASNFuzzGen)              & 3{,}803 & 265 \\
\rowcolor{gray!20}
Open5GS (AMF) & C  & \system                                   & \textbf{9{,}261} & \textbf{492} \\
\midrule
free5GC (AMF) & Go & RANsacked (ASNFuzzGen)          & 5{,}208 & 142 \\
\rowcolor{gray!20}
free5GC (AMF) & Go & \system                                   & \textbf{6{,}655} & \textbf{355} \\
\bottomrule
\end{tabular}
\caption{Code coverage of AMF/NGAP handling path between \system and \asnfuzzgen.}
\label{tab:coverage}
\end{table}
\mypara{Code coverage comparison with RANsacked}
\asnfuzzgen{}, introduced in RANsacked~\cite{ransacked}, converts byte
streams generated by AFL++~\cite{AFLplusplus} or Go
fuzzing~\cite{GoFuzzingDocs} into APER-decodable NGAP messages.
We compared \system{} with \asnfuzzgen{} on two AMF implementations:
Open5GS (C) and free5GC (Go). We gave each tool 24 hours per target.
This time budget allowed each fuzzer to generate and execute inputs
at its own rate without imposing the 32,000-input cap used in our
other experiments. For each target, we measured coverage from both
campaigns on the same instrumented build.

As shown in Table~\ref{tab:coverage}, \system{} covered 143.5\% more
lines and 85.7\% more functions than \asnfuzzgen{} on Open5GS. On
free5GC, it covered 27.8\% more statements and reached 355 functions,
2.5 times more functions than \asnfuzzgen{}.

\subsection{Bugs triggered by message selection and sequencing}\label{sequence_vs_selection}
\begin{table}[t]
\centering
\small
\begin{tabular}{lc}
\toprule
\textbf{Trigger} & \textbf{Unique bugs} \\
\midrule
Sequence mutation & 6 \\
Message selection & 5 \\
\midrule
\textbf{Total} & \textbf{\otherBugs{}} \\
\bottomrule
\end{tabular}
\caption{Unique bugs triggered by sequence mutation or message selection
across the five 5G Core implementations.}
\label{tab:sequence_selection_bugs}
\end{table}
As shown in Table~\ref{tab:bug_root_causes}, \system{} triggered
\otherBugs{} bugs by varying which message it sent and when it sent
it in a sequence. \system{} uses iterative deepening search~\cite{korf1985depth}
to explore protocol states. It draws on two classes of seeds during
state exploration and can select from 36 protocol message types when
appending a message to a sequence. This allows \system{} to test how
the AMF handles a message sent out of order or in a state where it
should be rejected. These \otherBugs{} bugs account for the findings
beyond the 34 triggered by message mutations. As shown in Table~\ref{tab:sequence_selection_bugs}, \system{} triggered six bugs by mutating message sequences and five by sending a message that the AMF should have rejected in its current protocol state.

\section{Security Implications}
\label{sec:bug-analysis}
We present three cases in which a compromised gNB can trigger bugs
discovered by \system{}. A syntactically malformed message crashed the
SD-Core AMF, a syntactically valid message with a procedure code
incompatible with its PDU type crashed the OAI AMF, and an out-of-order
message allowed a UE to register with the OAI AMF without completing
authentication.

\mypara{Syntactically malformed message: Lenient decoding in SD-Core}
A rogue gNB can crash the SD-Core AMF by sending a malformed
\textit{NGSetupRequest}. The NGAP specification defines the
\textit{RANNodeName} information element as a \textsc{PrintableString},
which restricts the characters it may contain. We encoded the field
as an \textsc{OCTET STRING} containing characters outside that set.
Both free5GC and SD-Core accepted the malformed field. In SD-Core,
the decoded value reached the NG setup handler, which crashed while
processing it and terminated the AMF.

A single gNB can therefore disrupt control-plane procedures for UEs
served by the same AMF, including those connected through other gNBs.
This case illustrates how an encoding mutation can expose a downstream
bug even when the decoder itself continues executing.

\mypara{Message sequence mutation: Authentication bypass in OAI}
\system{} triggered an authentication bypass by changing the order of
messages during UE registration. After sending an \textit{InitialUEMessage}
to initiate registration, \system{} sent an \textit{UplinkNASTransport}
carrying a \textit{SecurityModeComplete} before the UE had provided a
valid AKA challenge response. The OAI AMF first sent a rejection but
then sent an acceptance, moved the UE to the \texttt{5GMM-REGISTERED}
state, and assigned it a GUTI.

An
adversary controlling a gNB can send this sequence on behalf of a UE.
Although the AMF initially rejected the request, it subsequently
registered the UE without authenticating it.

\mypara{Contextually malformed message: Procedure code and PDU type mismatch in OAI}
\system{} crashed the OpenAirInterface AMF by sending a syntactically
valid NGAP message whose procedure code was incompatible with its PDU
type. In one case, the message used the \texttt{successfulOutcome} PDU
type for a procedure that permits only an \texttt{initiatingMessage}.
The AMF decoded the message but crashed while handling the unexpected
combination.

A rogue gNB can trigger this crash by changing the procedure code
while preserving the PDU type and message encoding. Terminating the AMF
can disrupt control-plane procedures for UEs served by other gNBs that
rely on the same AMF.

\section{Discussion}\label{sec:discussion}

\mypara{Test scope} \system tests the AMF through the N2 interface, sending NGAP messages and their embedded NAS payloads in the uplink direction, from the gNB to the AMF. It does not test the AMF's downlink handling.
Other network functions are tested only indirectly, through input the AMF forwards to them, as in the AUSF crash of Section~\ref{sec:rq1}. Within NGAP, \system's seed sequences cover NG Setup, UE registration, and PDU session establishment. Finally, \system mutates only the last message of each input, so bugs that require several malformed messages in a row are outside its scope.

\mypara{Selection flags} Profiles use Boolean flags rather than
fractional weights over mutation types. Fractional weights (e.g., 70\% value and 30\% encoding) are
compatible with \system{} but create many more profiles, which a bandit
needs more inputs to compare (Section~\ref{sec:allocation_unit}). Boolean selection flags still
yield fine-grained budget shares through selection frequency
(Figure~\ref{fig:mutation_budget_allocation}).

\mypara{Test Budget} Because each test case sets up and tears down an SCTP association, testing time varies based on how implementations are deployed. A fixed time budget would give faster targets more test cases. To make the evaluation fair we chose a fixed test budget of 32,000. 


\mypara{Timeouts}A timeout can be ambiguous. If a target silently discards an input, an assertion that expects a response may flag a violation even when the specification permits silent discard. Conversely, treating every timeout as benign could hide a violation when the procedure requires the target to send an \textit{Error Indication}. Each assertion must therefore account for the responses permitted for the specific procedure and input.

\mypara{Budget allocation} \system grouped the mutation operators into mutation profiles and applied allocation policy on the profiles instead of individual operators. We used Thompson sampling, a multi-armed bandit policy to allocate the budget. It continues to select every profile with nonzero probability. Whether other allocation policies allocate more efficiently is a direction to be studied in future.

\mypara{Bug deduplication}
\system{} uses signatures to group reports during testing. Different
message types or mutations can produce distinct signatures for the
same underlying bug. Keeping these reports separate reduces the risk
of merging distinct bugs, but it increases the manual effort needed
to identify reports that share a root cause. A direction for future
work is to determine which observable features reliably distinguish
root causes across different triggering inputs.

\mypara{Generality} The choice of how much testing effort to allocate to syntactically malformed messages and to syntactically valid but contextually incorrect messages extends beyond NGAP. Other cellular protocols that use ASN.1 and PER include S1AP in 4G, F1AP and XnAP in the 5G RAN, and E2AP in O-RAN. For these protocols, \system{} could reuse its PER mutation engine and dynamic allocation policy. Testing each protocol would require its ASN.1 schema and a harness that delivers inputs and monitors the target for crashes. Detecting decoding discrepancies would also require a reference decoder for that protocol, while detecting logical violations would require assertions derived from its specification.

The same allocation policy could also apply to ASN.1 inputs that use other encoding rules. For example, testing X.509 certificate processing would require a DER-aware mutation engine for encoding mutations and certificate-specific checks for contextual validity. We evaluated \system{} on NGAP, so its effectiveness on these other protocols remains to be measured.


\section{Related Work}
\label{sec:related}

\mypara{Fuzzing the 5G Core}
Prior work has tested 5G Core implementations at both the NAS and NGAP layers. \textsc{CoreCrisis}~\cite{corecrisis} uses automata learning and property-based oracles to detect logical bugs in NAS processing. \textsc{5GC-Fuzz}~\cite{5gcfuzz} tests both NAS and NGAP through message-sequence mutations and analyzes implementation logs to detect logical bugs. For NGAP, \textsc{RANsacked}~\cite{ransacked} uses a greybox approach that converts byte streams mutated by AFL++~\cite{AFLplusplus} into syntactically valid messages and relies on target instrumentation for coverage feedback. \textsc{AMFuzz}~\cite{amffuzz} and \textsc{FuzzyDoo}~\cite{fuzzydoo} intercept and mutate NGAP messages in transit to detect crashes. \textsc{FuzzyDoo} also mutates APER encodings, allocating effort uniformly across mutation types. \system{} introduces mutation profiles
combining value, structure, or encoding mutations.

\mypara{Structure-aware and stateful protocol fuzzing}
Structure-aware fuzzers use protocol specifications to guide message generation and mutation. For example, \textsc{Berserker}~\cite{Potnuru2021Berserker} uses ASN.1 specifications to mutate RRC messages. In stateful protocols, the sequence of preceding messages also determines which behavior a test can exercise~\cite{statefulgreybox, sequence_state, stateful_blackbox}. \textsc{Boofuzz}~\cite{boofuzz} supports user-defined message sequences, while greybox fuzzers guide state exploration using response codes~\cite{aflnet}, memory snapshots~\cite{StateAFL}, or instrumented state variables~\cite{nsfuzz}. \system{} builds on these approaches by exploring NGAP states and testing how the AMF handles both unexpected messages and mutations to expected messages in each state. During a campaign, it uses the target's observable behavior to adjust how often it selects mutation profiles that preserve message syntax or alter message structure and encoding.


\mypara{Mutation budget scheduling}
Greybox fuzzers adjust how often they select mutation operators during a campaign. MOpt~\cite{mopt2019} and DARWIN~\cite{darwin} use optimization strategies to tune operator selection probabilities, while SLOPT~\cite{koike2022slopt} and HavocMAB~\cite{havoc_mab} use bandit-based scheduling and Karamcheti et al.~\cite{karamcheti2018adaptive} apply Thompson sampling to mutation selection in greybox fuzzing. In NGAP fuzzing, several operators may contribute to a single test input, making it difficult to attribute the resulting behavior to any one operator. \system{} assigns the reward to the selected mutation profile, which specifies how often to apply value, structure, and encoding mutations. It thereby balances syntactically malformed and contextually incorrect messages.

\mypara{Bug detection in cellular protocols}
Cellular testing tools use several techniques to identify protocol violations. \textsc{DIKEUE}~\cite{dikeue} compares the behavior of pairs of LTE devices on the same message sequence and flags differences for investigation. \textsc{DoLTEst}~\cite{doltest} checks how an LTE device responds to invalid downlink messages against expectations derived from the specification. \textsc{LTEFuzz}~\cite{ltefuzz} uses UE-side logs to infer whether an invalid message was accepted or caused the UE to disconnect. At the decoder level, \textsc{BaseSpec}~\cite{basespec} analyzes baseband binaries to identify discrepancies between how a decoder handles message fields and what the specification requires. For crash detection, \textsc{CoreCrisis}~\cite{corecrisis} actively probes a 5G core after a missing NAS response to determine whether the core is still responsive. \system{} observes the SCTP channel for crashes and compares the AMF's handling of each NGAP input with that of a reference decoder and checks its observable responses against specification-derived assertions. Based on these findings \system{} allocates subsequent tests across mutation profiles.

\section{Conclusion}\label{sec:conclusion}

We presented \system{}, a black-box NGAP fuzzer that adjusts how much testing effort it spends on syntactically malformed messages and on syntactically valid messages with contextually incorrect values. The most productive balance depends on the implementation. A malformed message that one AMF rejects during decoding can reach a downstream handler in another. Across five AMFs, encoding and structure mutations triggered 20 of the 34 mutation-triggered bugs, while value mutations triggered the remaining 14.

Using feedback from crashes, assertion violations, and decoding discrepancies, \system{} found 34 mutation-triggered bugs, compared with 25 for the best fixed profiles selected separately for each implementation. \system{} found more bugs on three targets and matched the best static profile on the other two. Message selection and sequencing exposed 11 additional bugs, bringing the total to 45 previously unknown bugs, 26 of which received CVE identifiers. These results show that a black-box fuzzer can use observable behavior to decide how much testing effort to devote to malformed inputs on each target. 
The same allocation question arises in other ASN.1-based protocols whose decoders determine which inputs reach downstream logic. With a reference decoder and assertions for each protocol, \system{} could use observed behavior to adjust how often it generates syntactically malformed messages or syntactically valid messages with contextually incorrect values.

\bibliographystyle{IEEEtran}
\bibliography{references}




\appendix

\section{List of Abbreviations}
\label{app:abbrev}

\begin{description}[style=nextline,leftmargin=!,labelwidth=1.5cm,
                    itemsep=0pt,parsep=0pt,topsep=2pt]
  \item[5GC] 5G Core
  \item[AMF] Access and Mobility Management Function
  \item[APER] Aligned Packed Encoding Rules
  \item[ASN.1] Abstract Syntax Notation One
  \item[DoS] Denial of Service
  \item[NAS] Non-Access Stratum
  \item[NGAP] Next Generation Application Protocol
  \item[NF] Network Function
  \item[N1] Logical interface between UE and AMF for NAS signaling
  \item[N2] Interface between gNB and AMF carrying NGAP over SCTP
  \item[PER] Packed Encoding Rules
  \item[RAN] Radio Access Network
  \item[RRC] Radio Resource Control
  \item[SCTP] Stream Control Transmission Protocol
  \item[UE] User Equipment
  \item[LTE] Long Term Evolution
  \item[SBA] Service Based Architecture
  \item[gNB] gNodeB
  \item[AUSF] Authentication Server Function
  \item[PDU] Protocol Data Unit
  \item[SIM] Subscriber Identity Module
  \item[GMM] GPRS Mobility Management
  \item[3GPP] Third Generation Partnership Project
  \item[5G AKA] 5G Authentication and Key Agreement
  \item[IE] Information Element
  \item[BER] Basic Encoding Rules
  \item[DER] Distinguished Encoding Rules
\end{description}

\section{Tables}
\begin{table*}[htbp]
\centering
\scriptsize
\begin{tabular}{|p{0.6cm}|l|p{4.5cm}|c|p{1.8cm}|c|p{3cm}|}
\hline
\textbf{Bug ID} & \textbf{Target} & \textbf{Bug} & \textbf{Status} & \textbf{CVE} & \textbf{Type} & \textbf{Security Impact} \\ \hline\hline
C-1 & free5GC & 1 byte NAS PDU &  &  & Crash & Denial of Service \\ \hline
C-2 & free5GC & 5GS Mobile Identity crash &  &  & Crash & Denial of Service \\ \hline
C-3 & free5GC & Out of order message sequence & Patched & Assigned & Crash & Denial of Service \\ \hline
C-4 & free5GC & Crash due to PCF unavailability & Patched &  & Crash & Denial of Service \\ \hline
C-5 & OpenAirInterface & Large auth response &  & Assigned & Crash & Denial of Service \\ \hline
C-6 & OpenAirInterface & Invalid Procedure Code used for \textit{InitiatingMessage/SuccessfulOutcome} &  & Assigned & Crash & Denial of Service \\ \hline
C-7 & OpenAirInterface & Unimplemented Procedure & Patched & Assigned & Crash & Denial of Service \\ \hline
C-8 & OpenAirInterface & Decode failed & Patched & Assigned & Crash & Denial of Service \\ \hline
C-9 & SD-Core & Accessing ran context & Patched & Assigned & Crash & Denial of Service \\ \hline
C-10 & SD-Core & 5GS Mobile Identity &  & Assigned & Crash & Denial of Service \\ \hline
C-11 & SD-Core & Invalid UTF-8 in metric labels - binary data from NGAP used as string. Prometheus Label & Patched & Assigned & Crash & Denial of Service \\ \hline
C-12 & SD-Core & \textit{NGSetupRequest} - missing mandatory IE &  & Assigned & Crash & Denial of Service \\ \hline
C-13 & SD-Core & \textit{LocationReport} - Nil pointer dereference & Patched & Assigned & Crash & Denial of Service \\ \hline
C-14 & SD-Core & \textit{RANConfigurationUpdate} - configuration update before RAN registration & Patched & Assigned & Crash & Denial of Service \\ \hline
C-15 & SD-Core & \textit{NGReset} missing mandatory Cause IE & Patched & Assigned & Crash & Denial of Service \\ \hline
C-16 & SD-Core & \textit{PDUSessionResourceModifyIndication} - modification for non-existent session & Patched & Assigned & Crash & Denial of Service \\ \hline
C-17 & SD-Core & \textit{LocationReportingFailureIndication} - without UE context & Patched & Assigned & Crash & Denial of Service \\ \hline
C-18 & SD-Core & \textit{UERadioCapabilityCheckResponse} - Nil pointer dereference & Patched & Assigned & Crash & Denial of Service \\ \hline
C-19 & SD-Core & SM context missing in \textit{PDUSessionResourceModifyIndication}  &  & Assigned & Crash & Denial of Service \\ \hline
C-20 & SD-Core & SecurityHeaderType - Index out of range  &  &  & Crash & Denial of Service \\ \hline
C-21 & SD-Core & \textit{HandleRRCInactiveTransitionReport} nil pointer dereference &  & Assigned & Crash & Denial of Service \\ \hline
C-22 & Magma & Out of order message sequence. Send \textit{RegistrationCompete} after \textit{InitialUEMessage}  &  & Assigned & Crash & Denial of Service \\ \hline
D-1, D-2 & free5GC, SD-Core & Non Printable String is accepted where spec defines as \textit{PrintableString}  & D-1 Patched & Assigned & Decoder & Decoder Type Confusion \\
\hline
D-3, D-4, D-5 & free5GC, SD-Core, Open5GS & \textit{Criticality} is not checked by decoder, can be passed arbitrary criticality  & D-3 Patched & Assigned & Decoder & Improper handling, State de-synchronization in free5GC \\
\hline
D-6 & Open5GS & Duplicate IE is processed by the decoder, last IE replaces the previous IE values &  &  & Decoder & Resource Exhaustion \\
\hline
D-7 & Open5GS & Absent IE value is processed by the decoder &  &  & Decoder & -\\
\hline
D-8, D-9 & Magma, OAI & \texttt{NG-IoT-PagingDRX} is not accepted in NGSetupRequest &  & Assigned & Decoder & Interoperability may lead potential DoS \\
\hline
P-1, P-2 & OAI, Magma & Auth bypass &  & Assigned & Protocol & Authentication bypass \\ \hline
P-3, P-4 & OAI, Magma & Integrity bypass &  & Assigned & Protocol & Integrity protection bypass \\ \hline
P-5, P-6, P-7, P-8 & OAI, Magma, free5GC, SD-Core & Messages return \textit{successfulOutcome} before \textit{NGSetup} is completed &  & Assigned  & Protocol & Missing critical check \\ \hline
P-9, P-10, P-11, P-12 & OAI, Magma, free5GC, SD-Core & Non clear text IE is accepted as plain text &  & Assigned & Protocol & Fingerprinting \\ \hline
P-13 & Magma & UE Context persists &  & Assigned & Protocol & Denial of Service \\ \hline
P-14 & free5GC & Improper handling of \texttt{5GMM Capability} &  &  & Protocol & Denial of Service \\ \hline
\end{tabular}
\caption{Bugs discovered in 5G Core by \system{}. Rows grouping several
IDs (e.g., D-1, D-2) list the same flaw found in several implementations;
each implementation's instance is counted separately. free5GC and SD-Core
share decoder code but maintain separate forks, so a shared flaw was
reported and fixed in each.}
\label{tab:bugs}
\end{table*}
\begin{table*}[t]
\centering
\scriptsize
\begin{tabular}{|l|l|l|p{7cm}|}
\hline
\textbf{Type} & \textbf{Subtype} & \textbf{Category} & \textbf{Operations} \\ \hline\hline

\multirow{14}{*}{\textbf{Structure}} 
& \multirow{4}{*}{Sequence/SequenceOf} 
& Lower Bound (lb) & lb = ub, lb = lb + 1, lb = lb - 1, lb = random \\ \cline{3-4}
& & Upper Bound (ub) & ub = lb, ub = ub + 1, ub = ub - 1, ub = random \\ \cline{3-4}
& & Element Operations & reorder, duplicate, delete, 1 element, empty \\ \cline{3-4}
& & Preamble Operations & Flip, Truncate, bit size - 1, bit size + 1, all 0, all 1 \\ \cline{2-4}

& Choice 
& Choices & options + 1, options - 1, options * 2, options range (options, options * 2) \\ \cline{2-4}

& Enumerated 
& Elements & elements + 1, elements - 1, elements * 2, elements range (elements, elements * 2) \\ \cline{2-4}

& \multirow{5}{*}{Primitive} 
& \texttt{BIT STRING} & \texttt{PRINTABLE STRING}, \texttt{OCTET STRING} \\ \cline{3-4}
& & \texttt{OCTET STRING} & \texttt{PRINTABLE STRING}, \texttt{BIT STRING} \\ \cline{3-4}
& & \texttt{PRINTABLE STRING} & \texttt{OCTET STRING}, \texttt{BIT STRING} \\ \cline{3-4}
& & \texttt{INTEGER} & \texttt{BIT STRING} \\ \cline{3-4}
& & Lower Bound (lb) & lb = ub, lb = lb + 1, lb = lb - 1, lb = random \\ \cline{3-4}
& & Upper Bound (ub) & ub = lb, ub = ub + 1, ub = ub - 1, ub = random \\ \cline{3-4}
\hline

\textbf{Value} 
& & Value & Random (within range), boundary values, random bits \\ \hline

\textbf{Encoder} 
& & Length & length = max, length = 0, length = 1, length = length - 1 \\
\cline{3-4}
& & Value & value = value + value, no value, random, shorten \\
\cline{3-4}
& & Alignment & skip \\
\cline{3-4}
& & Extension bit & flip \\ \hline
\end{tabular}
\caption{Supported mutation operations by \system}
\label{tab:mutations}
\end{table*}

\end{document}